\pdfoutput=1
\documentclass[aps,pre,reprint,amsmath,amssymb,floatfix,superscriptaddress,nofootinbib,longbibliography]{revtex4-2}

\usepackage[utf8]{inputenc}
\usepackage[T1]{fontenc}
\usepackage{graphicx}
\usepackage{bm}
\usepackage{mathtools}
\usepackage{physics}
\usepackage{siunitx}
\usepackage{xcolor}
\usepackage[colorlinks=true,linkcolor=blue,citecolor=blue,urlcolor=blue]{hyperref}
\usepackage{xurl}

\newcommand{\bx}{\boldsymbol{x}}

\newcommand{\bz}{\boldsymbol{z}}
\newcommand{\ba}{\boldsymbol{a}}
\newcommand{\bmm}{\boldsymbol{m}}
\newcommand{\mhat}{\hat{\boldsymbol{m}}}
\newcommand{\bF}{\boldsymbol{F}}
\newcommand{\Dt}{\Delta_t}
\newcommand{\Gt}{\Gamma_t}
\newcommand{\Pemp}{\widetilde{P}}
\newcommand{\Ppop}{P_0}

\newcommand{\muT}{\tilde{\mu}}
\newcommand{\tS}{t_{\mathrm{S}}}
\newcommand{\tC}{t_{\mathrm{C}}}

\newcommand{\Zone}{Z_1}
\newcommand{\Zplus}{Z_{+}}
\newcommand{\Zminus}{Z_{-}}
\newcommand{\psip}{\psi_{+}}

\begin{document}

\title{Yang--Lee zeros in machine learning: speciation and collapse in generative diffusion models}

\author{McKinley K. Paul}
\email{mckinley.paul@gatech.edu}
\affiliation{Georgia Institute of Technology, School of Chemistry and Biochemistry}

\date{\today}

\begin{abstract}
Yang and Lee showed that phase transitions are signaled by zeros of the partition function that approach the physical axis in the thermodynamic limit. Later work showed that the way in which the zeros approach the axis gives the order of the transition. However, partition-function zeros have not been located for any statistical-mechanics model of machine learning. Biroli and coworkers showed that the backward trajectories of a generative diffusion model on a two-class Gaussian mixture, with the exact empirical score, pass through two transitions: speciation, at which a trajectory commits to a class, and collapse, at which it commits to a single training image and can no longer generalize. This work presents the first computation of the zero loci of these transitions in complex diffusion time, thus extending Yang--Lee analysis to models of learning. For speciation, the joint density of $N$ cloned backward trajectories, introduced here, is shown to be identical to the partition function of the Curie--Weiss magnet and thus shares its well-known zero locus. These zeros approach the real axis along $45^\circ$ rays, identifying speciation as a second-order transition. The rays also follow from K.C.\ Lee's two-phase cumulant expansion of the zero condition, which was developed for first-order transitions and is here extended to a second-order transition. For collapse, the training point on which a trajectory ends competes with a time-parameterized random energy model (REM) formed by the rest of its class, as found by Biroli and coworkers. The zeros show that collapse, which heralds the onset of memorization, is a first-order transition. Furthermore, its leading zero determines the width of the memorization regime at the finite training-set size conditions relevant to real diffusion models.
\end{abstract}

\maketitle

\section{Introduction}
\label{sec:introduction}

Generative models (such as the diffusion models studied here) learn the distribution of their training data and draw new samples from it.
A generative model is useful when it produces new samples from the underlying distribution its training data came from (generalization), rather than when it reproduces samples of the training data itself (memorization). Rather than trying to learn the underlying probability distribution of interest directly (as is attempted with Boltzmann machines~\cite{ackley1985learning} and autoregressive models~\cite{larochelle2011neural,oord2016pixel}), diffusion models learn a transformation from the easily sampled standard normal distribution to the probability distribution of interest (e.g., the probability distribution of naturally occurring images). 

\begin{figure*}
\centering
\includegraphics[width=\textwidth]{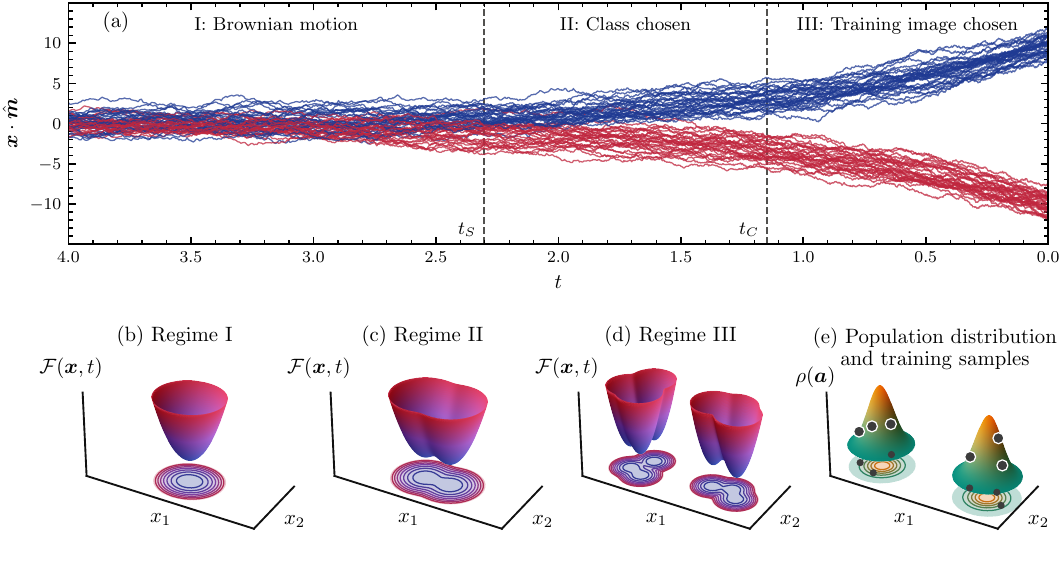}
\caption{The three dynamical regimes of the backward process. (a) Sixty backward trajectories of Eq.~(\ref{eq:backward}) with the exact empirical score, for $d=100$, $n=200$, $\muT=1$ and $\sigma=1$, projected onto the class axis $\bx\cdot\mhat$ and colored by the class in which each one ends. The dashed lines mark $\tS$ and $\tC$. (b)--(d) The free-energy surface $\mathcal{F}(\bx,t)=-\ln P(\bx,t)$ of a $d=2$ illustration with $n=6$ training points, in regime I (b) and regime II (c), from the population density $\Ppop$, and in regime III (d), from the empirical density $\Pemp$, with contours on the floor of each panel. (e) The data distribution $\rho(\ba)$ of the same illustration, plotted as a probability density, with the six drawn training points marked.}
\label{fig:trajectories}
\end{figure*}

The formalism used for this transformation arises from stochastic differential equations (SDEs) originally used to describe the trajectories of physical particles diffusing in solution (i.e., Brownian motion)~\cite{einstein1905bewegung,langevin1908theorie}. Thus, one can interpret the samples being generated with diffusion models as physical particles diffusing in some high-dimensional space under a changing (free) energy landscape. The ``forward process'' (Sec.~\ref{sec:diffusion}) describes the transformation of training data to the standard normal, which is accomplished by gradually adding white noise to the data along a trajectory according to the Ornstein--Uhlenbeck equation~\cite{uhlenbeck1930theory}. The ``backwards'' or reverse process transforms the standard normal distribution to samples, which is thus useful for inference (sample generation). During the inference process, denoising is performed and the trajectory of the sample (Fig.~\ref{fig:trajectories}(a)) is driven by the score, the gradient of the log of the noised data density. This noised data density is the Fokker--Planck probability distribution of the forward noising trajectories that encodes the underlying distribution of interest~\cite{sohldickstein2015deep,song2019generative,ho2020denoising,song2021scorebased}. With the exact empirical score, built directly from the training set itself, the generative process inevitably ``collapses'' onto the training dataset, meaning it can only reproduce samples from the training data~\cite{biroli2024dynamical}. Generalization of trained diffusion models must therefore arise from their approximate learning of the score~\cite{kadkhodaie2024generalization,yoon2023diffusion,biroli2024dynamical}. Instances of memorization have practical stakes as well, since trained diffusion models have been found to reproduce images from their training sets~\cite{carlini2023extracting,somepalli2023diffusion}, which comes with potential ethical~\cite{hagendorff2024mapping,moore2024creativity}, legal~\cite{sag2023copyright,andersen2024stability}, and regulatory~\cite{eu2024regulation} implications.

Biroli, Bonnaire, de Bortoli, and M\'ezard studied the behavior of diffusion models, including generalization vs. memorization, via the lens of statistical mechanics applied to the inference trajectories~\cite{biroli2024dynamical}. In their model system, dynamical regimes of the backwards trajectory become phases in the thermodynamic sense, and important points along the trajectory, such as selection of a class or collapse onto a training point, become phase transitions. Their model is diffusion on a two-class Gaussian mixture in $d$ dimensions, a classic, analytically tractable model in the statistical mechanics of learning~\cite{biehl1993statistical,biehl1994statistical,watkin1994optimal,barkai1994statistical} that has more recently become a common test case for diffusion models~\cite{shah2023learning,cui2024analysis}. They found that a backward trajectory passes through three regimes separated by two sharp transitions. At the speciation time $\tS$, the trajectory commits to one of the two classes, and at the later collapse time $\tC$ it commits to a single training image, after which it can only reproduce that image. Regime II, between the two transitions, is where the model generalizes. These transitions are sharp only in the limit of infinitely many training points and dimensions, while real models have finite numbers of both, so the width of the memorization regime at finite size matters in practice. Biroli et al.\ located speciation through a Landau-type expansion of the noised density and collapse through a mapping onto Derrida's random energy model (REM)~\cite{derrida1980random,derrida1981random}, in which the onset of memorization corresponds to the condensation of the REM into its glass phase~\cite{biroli2024dynamical}. Entropy and free-energy calculations of this kind are the standard route to understanding transitions in the statistical mechanics of learning, as in the storage capacities of the Hopfield network~\cite{amit1985storing} and of the perceptron~\cite{gardner1988space}, as reviewed in Refs.~\cite{hertz1991introduction,du2025physical}.

However, Yang and Lee famously showed that a different route to locating and understanding phase transitions is equally as viable as the classical methods. In particular, they showed that a phase transition can be located from the zeros of the partition function~\cite{yang1952statistical,lee1952statistical}. At finite size the partition function of a system with positive weights has no zeros on the physical axis, and a transition appears where its complex zeros pinch that axis in the thermodynamic limit. Fisher extended this picture from the complex fugacity to the complex temperature~\cite{fisher1965nature}. Furthermore, the way the zeros approach the axis gives rich information about the transition: at a first-order transition they (locally) cross the axis in an orthogonal line of uniformly spaced zeros~\cite{grossmann1967temperature,lee1994generalization}, while at a second-order transition they approach it at an angle set by the specific-heat exponent and amplitude ratio~\cite{grossmann1969phase,itzykson1983distribution}, which is $45^\circ$ for a wide class of systems such as the Curie--Weiss magnet~\cite{abe1967zeros}. Zeros have also famously been studied for nonequilibrium processes, in complex time for quantum quenches~\cite{heyl2018dynamical} and in the counting field for the trajectory ensembles of stochastic processes~\cite{flindt2013trajectory}. In the quantum dynamical zero literature, these are called Fisher zeros, because time enters there through Wick rotation as an imaginary inverse temperature~\cite{heyl2018dynamical}. Time plays no such role here, so the zeros studied here are referred to as complex-time zeros or Yang--Lee zeros more broadly.

Partition-function zeros have not, however, been located for any statistical-mechanics model of machine learning thus far. Bresler and coworkers proved a Yang--Lee zero-free region for ferromagnetic restricted Boltzmann machines and used the existence of such a zero-free region in an algorithm for learning such machines from data, without locating any zeros~\cite{bresler2019learning}. Neural-network quantum states have also been used to find the Lee--Yang zeros of quantum spin models~\cite{vecsei2023leeyang}. In both works the zeros serve as a tool, for improving a learning algorithm or for studying physical systems, and the zero loci for the learning models themselves are not found. The major books and reviews of the statistical mechanics of learning do not discuss the Yang--Lee point of view, nor the utility of zero loci in understanding a system's behavior~\cite{hertz1991introduction,zdeborova2016statistical,carleo2019machine,bahri2020statistical}.

Here, the zero loci of the transitions of the model of generative diffusion introduced by Biroli and coworkers are found. These are the first partition-function zeros located for a statistical-mechanics model of machine learning, and they are used to characterize its behavior and phase transitions, thus extending Yang--Lee theory to systems which model learning and computation rather than physical matter. The zeros also offer a direct route to a transition: writing down the leading exponential terms of a partition function, setting their sum to zero, and solving is often conceptually simpler than an entropy argument. 

The noised empirical density $\Pemp(\bx,t)$ is a partition function in the statistical-mechanics sense, so its zero loci have meaning for the trajectory regimes.
For speciation, the joint density of $N$ cloned trajectories that meet at a common point (an object constructed here, inspired by Biroli et al.'s numerical cloning experiment) is found to be identical to the Curie--Weiss partition function whose relevant zero locus was first found by Abe in 1967~\cite{abe1967zeros}. Its zeros therefore approach $\tS$ along Abe's $45^\circ$ rays~\cite{abe1967zeros}, allowing the identification of the speciation transition of the cloned system as a second-order transition, consistent with Ambrogioni's argument from the mean-field limit of a ``generative bath''~\cite{ambrogioni2025statistical}. These zeros also follow K.C.\ Lee's two-phase cumulant expansion of the zero condition~\cite{lee1994generalization}, which was developed for first-order transitions and is extended here to a second-order transition. For collapse, a single trajectory near its own training point sees that point compete with a time-parameterized REM formed by the rest of its class, as found by Biroli and coworkers. The complex-time zeros of this competition pinch the real axis at $\tC$, and in a suitably rescaled variable they lie on a circle, the hallmark of a first-order transition given by K.C.\ Lee's generalized circle theorem~\cite{lee1994generalization}. Finally, it is shown that the leading zero, whose approach to the real axis with system size is well known~\cite{itzykson1983distribution,janke2001strength}, sets the width of each transition at finite size~\cite{brandner2017experimental}, a circumstance which applies directly to real models with a finite number of training samples.

Yang--Lee theory is briefly summarized in Sec.~\ref{sec:zeros}, and the model and results of Biroli et al.\ in Sec.~\ref{sec:diffusion}. The zero loci of speciation and collapse are derived in Secs.~\ref{sec:speciation} and~\ref{sec:collapse}, and discussed in Sec.~\ref{sec:discussion}.

\section{Yang--Lee theory: partition-function zeros and phase transitions}
\label{sec:zeros}

The results of this work use only a small part of Yang--Lee theory, which is summarized here. The two-phase decomposition and K.C.\ Lee's theorem are derived in more detail elsewhere~\cite{paul2026yanglee,lee1994generalization}. Consider a partition function $Z(\lambda)$ that depends on a control parameter $\lambda$, such as a fugacity, an inverse temperature, or the diffusion time of Secs.~\ref{sec:speciation} and~\ref{sec:collapse}. For real $\lambda$ in the physical range ($\lambda \geq 0$), $Z$ is a sum of positive, nonzero Boltzmann weights and therefore cannot vanish. Thus, at finite size, every zero of $Z$ lies off the physical axis, and the zeros come in complex-conjugate pairs or lie on the negative real axis. When $Z$ is a polynomial in the fugacity $z$ with $Z(0)=1$, as for the grand canonical partition function, the partition function can be written as a product over its zeros $\{z_k\}$~\cite{yang1952statistical},
\begin{equation}
\ln Z(z) = \sum_k \ln\left(1-\frac{z}{z_k}\right).
\label{eq:zeros_product}
\end{equation}
For a $Z$ that is analytic but not a polynomial, as for the canonical partition function whose Fisher zeros lie in complex temperature, the Hadamard/Weierstrass factorization theorems~\cite{ahlfors1979complex} factor $Z$ into its zeros and a prefactor without zeros, so the picture described in this section also holds for the partition functions in diffusion time considered here. The free energy, and every thermodynamic quantity derived from it, is therefore determined by the zeros, and Yang and Lee proved that in the thermodynamic limit it is analytic wherever the zeros are absent~\cite{yang1952statistical}. A phase transition can therefore appear only where the zeros close in on the physical axis as the system size grows (the number of clones $N$ for speciation, and the number of training points $n$ and the dimension $d$ for collapse)~\cite{yang1952statistical,lee1952statistical}.

Near a transition between two phases, $a$ and $b$, the partition function can be split exactly into the contributions of each phase, $Z = Z_a + Z_b$, following K.C.\ Lee~\cite{lee1994generalization} and as in the two-phase decomposition of our previous work~\cite{paul2026yanglee}. Factoring out the geometric mean of the two terms gives
\begin{equation}
Z = 2\sqrt{Z_a Z_b}\,\cosh\!\left(\frac{1}{2}\ln\frac{Z_b}{Z_a}\right),
\label{eq:two_term}
\end{equation}
whose nontrivial zeros come from the $\cosh$ and satisfy
\begin{equation}
\ln\frac{Z_b}{Z_a} = \pm2\pi i\left(k-\tfrac{1}{2}\right), \qquad k=1,2,3,\ldots,
\label{eq:zero_condition}
\end{equation}
which is the starting point of K.C.\ Lee's expansion. A zero is therefore a value of the parameter at which the two phase contributions have equal magnitude and opposite sign, so that they cancel (as expected from the two-phase decomposition we started from: $0=Z_a + Z_b$). K.C.\ Lee's generalized circle theorem follows from expanding Eq.~(\ref{eq:zero_condition}) about coexistence in a cumulant expansion: to leading order, near the positive real axis, the zeros of a first-order transition between two phases lie on a circle in the fugacity~\cite{lee1994generalization}, a result Biskup and coworkers made rigorous for certain lattice models~\cite{biskup2000general}. The collapse transition has this two-term form, with $Z_a$ the contribution of the training point onto which a trajectory collapses and $Z_b$ that of the rest of its class (Sec.~\ref{sec:collapse}).

The way the zeros approach the real axis gives the order of the transition. Let $\delta = \lambda - \lambda_c$ be the displacement of the complexified parameter from the transition point and $\psi_i(\delta) = N^{-1}\ln Z_i(\delta)$ the log-partition-function density of phase $i=a,b$ (taken to be analytic at the transition point), which is related to the free-energy density by a factor of $-k_BT$; because of this close relation, and following Biroli et al.~\cite{biroli2024dynamical}, $\psi$ is sometimes called the free-energy density in this paper. Let $\Delta_n = \frac{\partial^n}{\partial\delta^n}(\psi_b(\delta)-\psi_a(\delta))|_{\delta=0}$ be the jump in its $n$th derivative across the transition, which is related to the difference across the two phases in the $n$th cumulant of the observable conjugate to $\delta$ (the particle number for the fugacity, the energy for the temperature). Since $\psi_a=\psi_b$ at the transition, Eq.~(\ref{eq:zero_condition}) becomes, to leading order in $N$,
\begin{equation}
\ln\frac{Z_b(\delta_k)}{Z_a(\delta_k)} = N\sum_{n\geq1}\frac{\Delta_n}{n!}\,\delta_k^n = \pm2\pi i\left(k-\tfrac{1}{2}\right).
\label{eq:zero_expansion}
\end{equation}
At a first-order transition, the first derivative jumps across the two phases ($\Delta_1\neq0$), and to leading order $\delta_k = \pm2\pi i(k-\tfrac{1}{2})/(N\Delta_1)$: the zeros near the transition point form a line that crosses the real axis at right angles. This is the local view of K.C.\ Lee's circle, with uniform spacing $2\pi/(N|\Delta_1|)$ and a density that stays finite at the axis~\cite{grossmann1967temperature,lee1994generalization}. If instead the first derivative is continuous and the second jumps ($\Delta_1=0$ and $\Delta_2\neq0$), then it is a second-order transition, and keeping the $\Delta_2$ term of Eq.~(\ref{eq:zero_expansion}) gives $\delta_k^2 = \pm4\pi i(k-\tfrac{1}{2})/(N\Delta_2)$. The zeros then lie on rays at $45^\circ$ to the real axis, at distances that grow as $\sqrt{k/N}$, with a density that vanishes at the transition point, the geometry found for second-order transitions by other approaches~\cite{grossmann1969phaselehmann,abe1967zeros,itzykson1983distribution}. K.C.\ Lee developed his expansion for first-order transitions, at which $\Delta_1\neq0$~\cite{lee1994generalization,lee1996zeros}. Here it is carried to $\Delta_1=0$, and the result is compared with the known speciation zeros in Sec.~\ref{sec:speciation}. In both cases, the leading zero approaches the axis as the system grows, as $1/N$ at a first-order transition and as $N^{-1/2}$ at a second-order transition, and its distance from the axis sets the width of the transition at finite size (see below). These two patterns are the ones found for collapse (Sec.~\ref{sec:collapse}) and speciation (Sec.~\ref{sec:speciation}).

\begin{figure}
\centering
\includegraphics[width=\columnwidth]{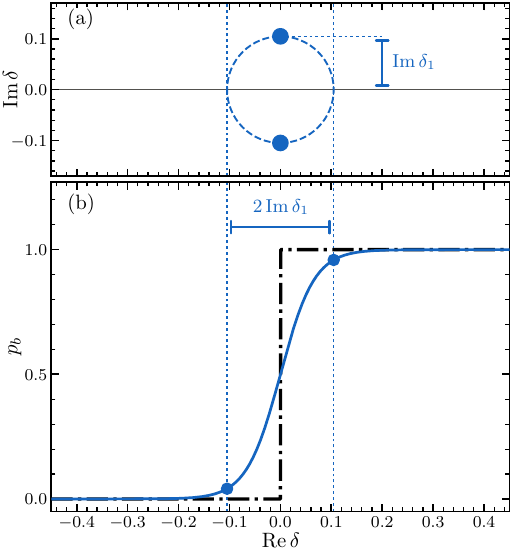}
\caption{Control of the width of a transition at finite size by the imaginary component of the leading zero, from the first term of K.C.\ Lee's expansion with $N\Delta_1=30$. (a) The leading pair of zeros in the complex plane of the displacement $\delta$ from the transition point. The circle of radius $\mathrm{Im}\,\delta_1$ meets the real axis at $\delta=\pm\mathrm{Im}\,\delta_1$. (b) The probability of phase $b$ on the physical axis, Eq.~(\ref{eq:zeros_width}), and its sharp $N\to\infty$ limit (dash-dot line). Across the phase transition window $-\mathrm{Im}\,\delta_1 < \delta <+\mathrm{Im}\,\delta_1$, $p_b$ rises from $4\%$ to $96\%$.}
\label{fig:width}
\end{figure}

Finally, and most important for applying this analysis to real diffusion models, the imaginary component of the leading zero, whose scaling with system size controls the finite-size behavior near the transition~\cite{itzykson1983distribution,janke2001strength}, sets the width of the transition at finite size, as is well known (see, e.g., Ref.~\cite{brandner2017experimental}). This fact is most easily seen at a first-order transition. Keeping only the first term of the expansion in Eq.~(\ref{eq:zero_expansion}) gives $\ln(Z_b/Z_a)=N\Delta_1\delta$ near the transition. The zeros of $Z_a+Z_b=Z_a(1+e^{N\Delta_1\delta})$ then lie at $\delta_k=\pm i\pi(2k-1)/(N\Delta_1)$, so that the leading zero lies at $\mathrm{Im}\,\delta_1=\pi/(N\Delta_1)$. On the real axis, the probability that the system is in phase $b$, $p_b=Z_b/(Z_a+Z_b)$,
thus has a familiar Fermi--Dirac like form ($f(E)=\frac{1}{1+e^{(E-\mu)/k_BT}}$) with $\mathrm{Im}\,\delta_1$ playing the role of $k_BT$: 
\begin{equation}
p_b(\delta)=\frac{1}{1+e^{-\pi\delta/\mathrm{Im}\,\delta_1}}.
\label{eq:zeros_width}
\end{equation}
Thus, $p_b$ rises from nearly zero to nearly one across a window of size $\sim\mathrm{Im}\,\delta_1$ about the transition point (Fig.~\ref{fig:width}), which is the classic finite-size rounding of a first-order transition over a width proportional to $1/(N\Delta_1)$~\cite{imry1980finite,binder1984finite,challa1986finite}. As the system grows, the leading zero approaches the real axis (once again note $\mathrm{Im}\,\delta_1=\pi/(N\Delta_1)$), and this window becomes infinitely narrow in the thermodynamic limit. The leading zero therefore sets the width of the transition, and thus the size of each regime, at finite size.

\section{The diffusion model of Biroli et al.\ and its dynamical regimes}
\label{sec:diffusion}

This section summarizes the model and results of Biroli, Bonnaire, de Bortoli, and M\'ezard~\cite{biroli2024dynamical} on which the rest of the paper builds. The results in Secs.~\ref{sec:diffusion:model} and~\ref{sec:diffusion:regimes} are wholly theirs; Sec.~\ref{sec:diffusion:partition} elaborates upon the reading of the noised density as a partition function that the zero analysis of Secs.~\ref{sec:speciation} and~\ref{sec:collapse} relies on.

\subsection{The model and its generative dynamics}
\label{sec:diffusion:model}

The training data set consists of $n$ points $\ba^\mu\in\mathbb{R}^d$, $\mu=1,\dots,n$, drawn from an underlying population probability distribution $\rho(\ba)$, which in the model of Biroli et al.\ is a mixture of two Gaussian classes of equal weight, shown for a $d=2$ illustration in Fig.~\ref{fig:trajectories}(e),
\begin{equation}
\rho(\ba) = \frac{1}{2}\,[\mathcal{N}(\ba;\bmm,\sigma^2) + \mathcal{N}(\ba;-\bmm,\sigma^2)],
\label{eq:rho}
\end{equation}
where
\begin{equation}
\mathcal{N}(\bx;\mathbf{u},v) = \frac{1}{(2\pi v)^{d/2}}\exp\!\left(-\frac{|\bx-\mathbf{u}|^2}{2v}\right)
\label{eq:gaussian}
\end{equation}
is the $d$-dimensional normal density with mean $\mathbf{u}$ and variance $v$ in each component. The two classes of the underlying distribution have means $\pm\bmm$ and variance $\sigma^2$, with $m=|\bmm|=\muT\sqrt{d}$, where $\sigma$ and $\muT$ are constants of order one~\cite{biroli2024dynamical}. In the forward process each point is noised by $d$ independent Ornstein--Uhlenbeck equations,
\begin{equation}
d\bx = -\bx\,dt + d\mathbf{B}(t),
\label{eq:ou_forward}
\end{equation}
where $d\mathbf{B}$ is $\sqrt{2}$ times the increment of a standard Wiener process, which adds Gaussian white noise~\cite{biroli2024dynamical}. Starting from the training data points, the density of the noised trajectories at time $t$ is the solution of the corresponding Fokker--Planck equation,
\begin{equation}
\Pemp(\bx,t) = \frac{1}{n}\sum_{\mu=1}^{n}\frac{1}{(2\pi\Dt)^{d/2}}\exp\!\left(-\frac{|\bx-\ba^\mu e^{-t}|^2}{2\Dt}\right),
\label{eq:Pemp}
\end{equation}
a sum of Gaussians centered on the shrinking training points $\ba^\mu e^{-t}$ with variance $\Dt = 1-e^{-2t}$. At long times $\Pemp(\bx,t)$ tends to the standard normal distribution. Samples are generated by running the process backward in time according to Anderson's reverse-time theorem~\cite{anderson1982reversetime},
\begin{equation}
-d\bx = \left[\bx + 2\bF(\bx,t)\right]dt + d\mathbf{B}(t),
\label{eq:backward}
\end{equation}
where the noise kicks $d\mathbf{B}$ are drawn independently of those in the forward direction and $\bF(\bx,t) = \grad\ln\Pemp(\bx,t)$ is the exact empirical score~\cite{biroli2024dynamical}. As shown by Anderson, the backward process has the same marginals as the forward one~\cite{anderson1982reversetime,haussmann1986time}, so a trajectory started from the standard normal at large $t$ is distributed according to $\Pemp(\bx,t)$, just like the forwards trajectories, and thus ends on one of the training points at $t=0$ where each of the forward ones begins. With the exact empirical score the model therefore always memorizes in the end, and the question Biroli et al.\ answered using statistical mechanics is ``at what point during the backward trajectory does a particle commit to a class?'', and also, ``when does it commit to a specific training data point?''.

Noising the underlying distribution $\rho(\ba)$ rather than the training set gives the population Fokker--Planck probability density
\begin{equation}
\Ppop(\bx,t) = \frac{1}{2}\,\mathcal{N}(\bx;\bmm e^{-t},\Gt) + \frac{1}{2}\,\mathcal{N}(\bx;-\bmm e^{-t},\Gt),
\label{eq:Ppop}
\end{equation}
with $\Gt = \Dt + \sigma_t^2$ and $\sigma_t^2 = \sigma^2 e^{-2t}$. For $t$ well above the collapse time, $\Ppop(\bx,t)$ is a suitable approximation for $\Pemp(\bx,t)$~\cite{biroli2024dynamical}.

\subsection{Three dynamical regimes}
\label{sec:diffusion:regimes}

Biroli et al.\ found that a backward trajectory passes through three regimes~\cite{biroli2024dynamical}; they are shown in Fig.~\ref{fig:trajectories}. In regime I, at the start of the backward process, the trajectory has not yet chosen a class and diffuses in a single basin, as in Fig.~\ref{fig:trajectories}(b). At the speciation time $\tS$ the free-energy surface splits into one basin for each class, and the trajectory commits to one of them [Fig.~\ref{fig:trajectories}(c)]. In regime II the trajectory generates the features of its class without being attracted to any single training point, and this is the regime in which the model generalizes. At the collapse time $\tC$ the surface breaks up into wells around the individual training points, and in regime III the trajectory falls into one of them and ends on that training point, as expected in the memorization regime [Fig.~\ref{fig:trajectories}(d)].

Biroli et al.\ derived each transition time in several ways~\cite{biroli2024dynamical}, but only one route for each time is summarized here. For speciation, a dynamical mean-field equation was used to locate the transition time. In this scheme, the order parameter is the projection of the backward trajectory onto the class axis, $q = \bmm\cdot\bx/\sqrt{d}$. Early in the backward process each component of $\bx$ interacts with all the others only through $q$, a dynamical mean-field structure, and $q$ itself obeys a Langevin equation, $-dq = -\partial_q V(q,t)\,dt + d\eta$, where $d\eta$ is a one-dimensional Gaussian white noise, in the effective potential~\cite{biroli2024dynamical}
\begin{equation}
V(q,t) = \frac{1}{2}q^2 - 2\muT^2\ln\cosh\!\left(q\,e^{-t}\sqrt{d}\right).
\label{eq:Vq}
\end{equation}
At large $t$ this potential has a single well at $q=0$. As $t$ decreases, its curvature at $q=0$ changes sign and it develops a double well, one well for each class, so that a trajectory must commit to one of them. This is spontaneous symmetry breaking~\cite{raya2023spontaneous}, as in a ferromagnet cooled below its Curie temperature, with $V$ playing the role of the Landau free energy and $q$ that of the magnetization. Setting the curvature of $V$ at $q=0$ to zero, $\partial_q^2 V(0,t)=0$, locates the critical point in time and gives the speciation time
\begin{equation}
\tS = \frac{1}{2}\ln\left(d\muT^2\right) + \frac{1}{2}\ln 2,
\label{eq:tS}
\end{equation}
which importantly differs from the speciation time found by their other routes (and us here in Sec.~\ref{sec:speciation}), $\tS=\frac{1}{2}\ln(d\muT^2)$, only by the constant $\frac{1}{2}\ln 2$, so that the two expressions are equivalent at large $d$~\cite{biroli2024dynamical}. Biroli et al.\ also cloned a backward trajectory at time $t$ into two trajectories evolving with independent noise and computed the probability $\phi(t)$ that the two clones end in the same class, which as $d\to\infty$ changes at $\tS$~\cite{biroli2024dynamical}.

For collapse, Biroli et al.\ mapped the trajectory's density onto a time-parameterized version of Derrida's REM~\cite{derrida1980random,derrida1981random}. Considering a trajectory near its own training point, $\bx = \ba^1 e^{-t} + \bz\sqrt{\Dt}$ with $\bz$ a standard normal vector, Biroli and coworkers split the sum in Eq.~(\ref{eq:Pemp}) into three parts~\cite{biroli2024dynamical},
\begin{equation}
\Pemp(\bx,t) \propto \Zone + \Zplus + \Zminus,
\label{eq:collapse_split}
\end{equation}
the contribution $\Zone = e^{-|\bz|^2/2}\simeq e^{-d/2}$ of the trajectory's own training point (since $|\bz|^2\simeq d$ for a standard normal vector in $d$ dimensions), and the contributions $\Zplus$ and $\Zminus$ of the other training points of its class and of the other class respectively, each $Z_\pm$ a sum of terms arising from the other training points in each class: $Z_\pm = \sum_{\mu_\pm} e ^{-|\bx-\ba^\mu e^{-t}|^2/2\Dt}$. With $n = e^{\alpha d}$ and $\alpha$ fixed as $n,d\to\infty$, $\Zplus$ is the partition function of about $n/2$ random energy levels at unit temperature, a random energy model (REM)~\cite{derrida1980random,derrida1981random}, whose free-energy density Biroli et al.\ computed in the annealed approximation as
\begin{equation}
\psip(t) = \lim_{d\to\infty}\frac{1}{d}\ln\Zplus = \alpha + \frac{1}{2}\ln\frac{\Dt}{\Dt+\sigma_t^2} - \frac{1}{2}
\label{eq:psi_plus}
\end{equation}
in its high-temperature phase (SI Eq.~29 of Ref.~\cite{biroli2024dynamical}); this annealed $\psip$, continued to complex $t$, is also used for the zeros in Sec.~\ref{sec:collapse}. The other class contributes less, $\Zminus/\Zplus\to0$~\cite{biroli2024dynamical}, so the competition is between $\Zone$, with $d^{-1}\ln\Zone = -\frac{1}{2}$, and $\Zplus$. For $t<\tC$, $\psip<-\frac{1}{2}$ and $\Zone$ dominates; this is the glass phase of the REM, in which the trajectory is attracted to its own training point. For $t>\tC$, $\Zplus$ dominates and the REM is in its liquid phase. To locate the collapse time, Biroli et al.\ set the two exponential rates equal, $\psip(\tC) = d^{-1}\ln\Zone = -\frac{1}{2}$: this is the time at which the trajectory's own training point and the rest of its class contribute equally to $\Pemp(\bx,t)$ at leading exponential order in $d$, and it gives
\begin{equation}
\tC = \frac{1}{2}\ln\left(1+\frac{\sigma^2}{n^{2/d}-1}\right),
\label{eq:tC}
\end{equation}
which is of order one only when $n$ grows exponentially with $d$~\cite{biroli2024dynamical}. Biroli et al.\ obtained the same time from a general criterion, as the time at which the excess entropy density of the noised data crosses zero~\cite{biroli2024dynamical}.

\subsection{The noised density as a partition function}
\label{sec:diffusion:partition}

At fixed position $\bx$, Eq.~(\ref{eq:Pemp}) is a sum over the training points $\mu$. Writing it as
\begin{equation}
\Pemp(\bx,t) = C_t\sum_{\mu=1}^{n} e^{-E_\mu(\bx,t)}, \qquad E_\mu(\bx,t) = \frac{|\bx-\ba^\mu e^{-t}|^2}{2\Dt},
\label{eq:Pemp_Z}
\end{equation}
with $C_t = n^{-1}(2\pi\Dt)^{-d/2}$, shows that $\Pemp(\bx,t)$ is, up to a prefactor with no zeros, the partition function of $n$ states with energies $E_\mu$ at unit temperature. It was for this reason that Biroli et al.\ could call the pieces $\Zplus$ and $\Zminus$ partition functions as in Sec.~\ref{sec:diffusion:regimes}~\cite{biroli2024dynamical}. The corresponding free energy is $\mathcal{F}(\bx,t) = -\ln\Pemp(\bx,t)$, and the score is the mean force,
\begin{equation}
\bF(\bx,t) = -\grad\mathcal{F}(\bx,t) = \sum_{\mu=1}^{n} p(\mu|\bx,t)\,\frac{\ba^\mu e^{-t}-\bx}{\Dt},
\label{eq:mean_force}
\end{equation}
where
\begin{equation}
p(\mu|\bx,t) = \frac{e^{-E_\mu(\bx,t)}}{\sum_{\nu=1}^{n} e^{-E_\nu(\bx,t)}}
\label{eq:boltzmann_weight}
\end{equation}
is the Boltzmann weight of training point $\mu$. A backward trajectory therefore diffuses on the time-dependent free-energy surface $\mathcal{F}(\bx,t)$ of Fig.~\ref{fig:trajectories}(b)--(d). In other words, the force $\bF$ on the backwards trajectory (the score) comes from the free-energy surface arising from the empirical density: $\bF = -\grad\mathcal{F}(\bx,t)$, where $\mathcal{F}(\bx,t) = -\ln\Pemp(\bx,t)$. Recalling the fundamental bridge relation of statistical mechanics, $\mathcal{F} = -\ln Z$, the Fokker--Planck probability distribution also plays the role of a partition function from this perspective and thus its zeros are the usual Yang--Lee object. A zero of $\Pemp(\bx,t)$ is a pole of the score, in the same way that a zero of $Z$ makes the derivatives of $\ln Z$ singular.

The partition function interpretation of the Fokker--Planck probability distribution thus applies to both transitions. A probability density is treated here as a partition function when it is a sum of Boltzmann-like weights. For collapse the number of training points $n=e^{\alpha d}$ and the dimension $d$ together play the role of system size.
Biroli et al.\ located $\tS$ and $\tC$ as described above. The zero loci of these two partition functions in complex diffusion time will be derived in the next two sections.

\section{Complex-time zero locus of speciation}
\label{sec:speciation}

Speciation takes place early in the backward process, well before the energy wells of specific training points are discernible in $\mathcal{F}(\bx,t)$ [Figs.~\ref{fig:trajectories}(b) and \ref{fig:trajectories}(c)], so, as noted by Biroli et al., the population density $\Ppop(\bx,t)$ of Eq.~(\ref{eq:Ppop}) is a good approximation for $\Pemp(\bx,t)$~\cite{biroli2024dynamical} and is used for speciation throughout this section. For simplicity the class variance is set to $\sigma=1$, so that $\Gt=1$ at all times; the general case is treated at the end of Sec.~\ref{sec:speciation:cw}. Along the class axis, with unit vector $\mhat=\bmm/|\bmm|$ and coordinate $x=\bx\cdot\mhat$, the two-Gaussian population density of a single trajectory can be written as
\begin{align}
P_\parallel(x,t) &= \frac{1}{2\sqrt{2\pi}}\left[e^{-(x-\kappa)^2/2} + e^{-(x+\kappa)^2/2}\right] \nonumber\\
&= \frac{1}{2\sqrt{2\pi}}\,e^{-(x^2+\kappa^2)/2}\left(e^{\kappa x} + e^{-\kappa x}\right) \nonumber\\
&= \frac{1}{\sqrt{2\pi}}\,e^{-(x^2+\kappa^2)/2}\cosh(\kappa x),
\label{eq:Ppar}
\end{align}
where the two Gaussians of Eq.~(\ref{eq:Ppop}), projected onto the class axis, are centered at $\pm\kappa$ with unit variance, $\kappa = m e^{-t} = e^{\tS-t}$ (since $m=\muT\sqrt{d}=e^{\tS}$).
As a function of complex $t$ at fixed $x$, the prefactor $e^{-(x^2+\kappa^2)/2}$ never vanishes, and the zeros come from the well-known zeros of $\cosh(\kappa x)$, which vanishes where $\kappa x = \pm i\pi(k-\frac{1}{2})$, $k=[1,2,\dots]$. These zeros lie on the horizontal lines $\mathrm{Im}\,t=(2j+1)\pi/2$, $j\in\mathbb{Z}$, and never approach the real axis, because the sum has only two terms. There is nothing to push the locus to the real axis as system size grows (as defined by Biroli et al.: their thermodynamic limit $n,d \to \infty$ with $\alpha$ fixed to maintain $n = \exp(\alpha d)$). This is why speciation is an event that occurs over ``a window of time of order one'' in $t$ for a single trajectory~\cite{biroli2024dynamical}, and thus, this is not a phase transition, consistent with Biroli et al.'s finding that the cross-over becomes a phase transition only over time scales of order $\tS$. As $d\to\infty$, nothing becomes non-analytic at fixed $t$, since the zeros stay a distance $\pi/2$ from the real axis~\cite{yang1952statistical}, and the crossover sharpens only in the rescaled time $t/\tS$. One can then speculate that some extensive parameter must be introduced to the zero locus which will drive the locus to pinch the real axis in the appropriate limit. Such a parameter, the number of cloned trajectories, is introduced in the next subsection, Sec.~\ref{sec:speciation:clones}. 

\subsection{Cloned trajectories meeting at a point}
\label{sec:speciation:clones}

Inspired by the cloning experiment of Biroli et al.~\cite{biroli2024dynamical}, the extensive parameter we introduce here is a number $N$ of cloned trajectories. However, our clones and theirs are slightly different mathematical objects: in their experiment, a single backward trajectory is run from the standard normal down to time $t$, where it is split into two clones that continue to $t=0$ with independent noise, and the probability that the two clones end in the same class, $\phi(t)$, is the object they considered through numerical experiments and analytically via Bayes's theorem. Their cloning point is wherever that one trajectory happens to be at time $t$, so it is distributed according to $\Ppop$, and there are always two clones. The construction used here differs in two respects: the clones are $N$ independent trajectories only required to meet at a common point $\bx$ at time $t$, and the number of clones, $N$, is a free parameter that can be taken to infinity extensively. In other words, our clones share only the point $(\bx,t)$ while Biroli et al.'s clones share the entire backwards trajectory up to point $(\bx,t)$. Thus, from the forward trajectory perspective, our clones can be considered as $N$ trajectories drawn i.i.d.\ from the starting distribution $\rho(\ba)$, which are constrained to meet at point $(\bx,t)$.

Since each clone is distributed according to $P_\parallel(x,t)$, the joint density for all $N$ to meet at $x$ is $P_\parallel(x,t)^N$, as follows from independence. The directions perpendicular to the class axis carry the same Gaussian for both classes and only contribute a prefactor with no zeros, so the class axis alone is kept. The meeting point $x$ is the order parameter of the cloned system. In the Brownian regime the clones meet midway between the two classes, and $\langle|x|\rangle_N\to0$ as $N\to\infty$; however, after speciation, they meet near one class or the other, and $\langle|x|\rangle_N$ stays nonzero as $N\to\infty$. The signed average $\langle x\rangle_N$ is zero at every $t$ by symmetry, so, as for the magnetization of a finite magnet in zero field, its magnitude is used. The specific side chosen for a trajectory is a result of spontaneous symmetry breaking~\cite{raya2023spontaneous}, and one may intuit, by analogy with the bifurcation of the free-energy surface of a magnet, that the transition is continuous and not first order, and Ambrogioni argued from the mean-field limit of a ``generative bath'' that symmetry breaking in diffusion models of delta-function distributions is a second-order transition~\cite{ambrogioni2025statistical}. However, for the cloned system, whether $\langle|x|\rangle_N$ jumps discontinuously at $\tS$ or grows continuously from zero has not been demonstrated up to now, and this distinction between a first- and a second-order transition is what the zeros determine below. Because $x$ is a state variable for each instance of the cloned system, it is summed over in their joint partition function, as the magnetization is summed over in the partition function of a ferromagnet. The result is the $N$-clone partition function
\begin{equation}
\mathcal{Z}_N(t) = \int dx\,P_\parallel(x,t)^N.
\label{eq:ZN}
\end{equation}

The object $\mathcal{Z}_N$ is a partition function for the same reason that $\Pemp(\bx,t)$ is. Writing each factor of $P_\parallel$ as the sum of its two class contributions, $P_\parallel = \frac{1}{2}(G_+ + G_-)$ with $G_s(x) = (2\pi)^{-1/2}e^{-(x^2+\kappa^2)/2}e^{s\kappa x}$, gives
\begin{equation}
P_\parallel(x,t)^N = \frac{e^{-N(x^2+\kappa^2)/2}}{(8\pi)^{N/2}}\sum_{s_1,\dots,s_N=\pm1} e^{\kappa x M},
\label{eq:labels}
\end{equation}
a sum over the class states $s_i$ of the clones, where $s_i$ can be read as the class in which clone $i$ ends. Each class state can thus be interpreted as an Ising spin and $M=\sum_{i=1}^N s_i$ as the net magnetization.

\subsection{Reduction to the Curie--Weiss model}
\label{sec:speciation:cw}

The Gaussian integral over $x$ in Eqs.~(\ref{eq:ZN}) and (\ref{eq:labels}) gives
\begin{equation}
\mathcal{Z}_N(t) \propto e^{-N\kappa^2/2}\sum_{R=0}^{N}\binom{N}{R}\exp\!\left[\frac{K\,(N-2R)^2}{2N}\right],
\label{eq:cw}
\end{equation}
where $K=\kappa^2=e^{2(\tS-t)}$, $R$ is the number of clones with $s_i=-1$, and the prefactor has no zeros. The sum is the partition function of the Curie--Weiss (Husimi--Temperley) model in zero field, in which every pair of $N$ spins is coupled with strength $K/N$~\cite{temperley1954mayer,katsura1955phase,abe1967zeros,deger2020leeyang,krasnytska2016partition}. The diffusion time enters only through the coupling $K$, so complex $t$ is complex coupling, and the critical point of the Curie--Weiss model, $K=1$, is $t=\tS=\frac{1}{2}\ln(d\muT^2)$, the speciation time found by Biroli et al.\ (Sec.~\ref{sec:diffusion:regimes}).

\begin{figure}
\centering
\includegraphics[width=\columnwidth]{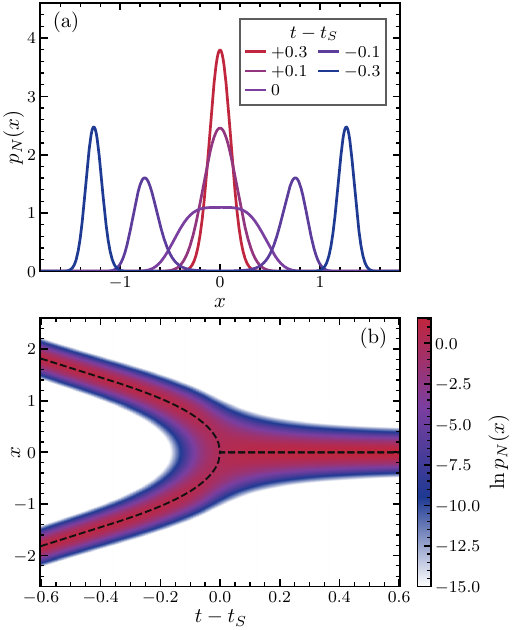}
\caption{The meeting point of $N=200$ cloned trajectories as an order parameter ($\sigma=1$). (a) Distribution $p_N(x)$ of the class-axis coordinate $x$ of the meeting point at five times around $\tS$. (b) $\ln p_N(x)$ as a function of $x$ and $t-\tS$; the dashed lines mark its maxima, $x=0$ above $\tS$ and $x=\pm x^\ast$ below.}
\label{fig:clones}
\end{figure}

The distribution of the meeting point, $p_N(x)\propto P_\parallel(x,t)^N\propto e^{N[\ln\cosh(\kappa x)-x^2/2]}$, is the distribution of the order parameter, and it is shown for $N=200$ in Fig.~\ref{fig:clones}. Above $\tS$ it has a single peak at $x=0$, the paramagnetic phase, which corresponds to regime I. Below $\tS$ it has two peaks at $\pm x^\ast$, the two ferromagnetic phases, which correspond to the two classes of regime II, with $x^\ast = \kappa\tanh(\kappa x^\ast)$ the Curie--Weiss self-consistency condition~\cite{kochmanski2013curie}. Speciation of the cloned system is therefore the symmetry-breaking transition of a Curie--Weiss magnet, in agreement with the double-well potential of Biroli et al.\ (Sec.~\ref{sec:diffusion:regimes}). For $\sigma\neq1$ the same reduction holds in the coordinate $x/\sqrt{\Gt}$, with coupling $K = m^2e^{-2t}/\Gt$, which equals one at $t=\frac{1}{2}\ln(d\muT^2+1-\sigma^2)$, a shift from $\tS$ that vanishes at large $d$.

\subsection{The zero locus}
\label{sec:speciation:locus}

Because $\mathcal{Z}_N$ is identical to the Curie--Weiss partition function, its zeros are identical to those of the Curie--Weiss (Husimi--Temperley) model. The zero locus of the Curie--Weiss model in complex coupling was first found by Abe, who showed by a saddle-point method that the zeros leave the critical point $K=1$ along rays at $45^\circ$ to the real axis, at distances from $K=1$ that grow as $\sqrt{k/N}$, and with a density that vanishes there~\cite{abe1967zeros}. Including the Gaussian prefactors of the saddles, the zeros near $K=1$ satisfy, with $r=1-K$,
\begin{equation}
\frac{3N}{4}\,r_{k}^2 = -\frac{1}{2}\ln 2 \pm i\pi\left(2k-\frac{1}{2}\right), \qquad k=1,2,\dots,
\label{eq:cw_zeros}
\end{equation}
so that, in diffusion time, $t_{k}-\tS = -\frac{1}{2}\ln(1-r_{k})\approx r_{k}/2$: the zeros leave $\tS$ at $45^\circ$ on the ordered side, $t<\tS$, and the leading zero lies at a distance $|t_1-\tS|\approx\sqrt{\pi/2N}$.

To apply K.C.\ Lee's expansion of Sec.~\ref{sec:zeros}, the sum in Eq.~(\ref{eq:cw}), or equivalently the integral over the meeting point in Eq.~(\ref{eq:ZN}), is split into the contributions of the peaks of $p_N(x)$ (Fig.~\ref{fig:clones}): $Z_{\rm para}$ from the paramagnetic peak at $x=0$, and $Z_{\rm ferro}$ from the pair of ferromagnetic peaks at $\pm x^\ast$, which are mirror images with the same free-energy density and so count as one phase. Evaluating each peak by Laplace's method gives, near $K=1$ and with $\delta=K-1$,
\begin{equation}
Z_{\rm para}\approx\frac{2^N}{\sqrt{-\delta}}, \qquad Z_{\rm ferro}\approx\frac{2\cdot2^N}{\sqrt{2\delta}}\,e^{3N\delta^2/4},
\label{eq:cw_phases}
\end{equation}
where the square roots come from the widths of the peaks and the factor of 2 in $Z_{\rm ferro}$ counts its two peaks. The free-energy densities of the two phases therefore differ by $\frac{3}{4}\delta^2$, so that $\Delta_1=0$ and $\Delta_2=3/2$, the jump in the second derivative of the free-energy density at $K=1$. Recall the second-order transition zero condition of Sec.~\ref{sec:zeros}, keeping only the $\Delta_2$ term of Eq.~(\ref{eq:zero_expansion}): $\frac{N\Delta_2}{2}\delta_k^2=\pm i\pi(2k-1)$. This equation is of the same form as that arrived at by Abe in Eq.~(\ref{eq:cw_zeros}) above via saddle-point methods, recognizing $\delta_k = K_k-1 = -r_k$. With $\Delta_2=3/2$, this becomes $\frac{3N}{4}r_k^2=\pm i\pi(2k-1)$, which is Eq.~(\ref{eq:cw_zeros}) except that the Gaussian prefactors shift its right-hand side by $-\frac{1}{2}\ln 2\pm i\pi/2$. This shift is the term of order one dropped from Eq.~(\ref{eq:zero_expansion}), $-\ln a$, where $a$ is the ratio of the prefactors of the two phases in Eq.~(\ref{eq:cw_phases}), as for two phases added with unequal prefactors in K.C.\ Lee's expansion~\cite{lee1994generalization}. Its modulus, $|a|=\sqrt{2}$, combines the factor of 2 from the two ferromagnetic peaks with the ratio of the peak widths, and its phase comes from $\sqrt{-\delta}/\sqrt{\delta}=\mp i$ on the rays where the zeros lie, so that $a=\sqrt{2}\,e^{\mp i\pi/2}$. The square roots in Eq.~(\ref{eq:cw_phases}) also show that each contribution is real on only one side of the transition. For $\delta<0$ the ferromagnetic saddles lie at imaginary $x^\ast$, away from the real $x$ over which Eq.~(\ref{eq:ZN}) is integrated, so they do not contribute and only the real $Z_{\rm para}$ remains. For $\delta>0$ the point $x=0$ is a minimum of $p_N(x)$ [Fig.~\ref{fig:clones}(b)] and $Z_{\rm para}=\pm i\,2^N/\sqrt{\delta}$ just above and below the real axis; the two signs cancel on the axis, where the partition function is given by the real $Z_{\rm ferro}$, and off the axis $Z_{\rm para}$ contributes with the phase that appears in $a$. Both contributions are thus present only for complex $\delta$ on the ordered side, which is where the zeros lie. In this view, a first-order transition is a competition between two phases that are both present on the real axis on either side of it, while a second-order transition is the birth of a phase: above $\tS$ the ferromagnetic saddles are present only at imaginary $x^\ast$, and at $\tS$ they arrive on the real axis and become the two classes, while the paramagnetic saddle, which is no longer a peak, contributes only at complex $\delta$. The known zeros of $\mathcal{Z}_N$ thus follow K.C.\ Lee's two-phase expansion carried to a second-order transition.

\begin{figure}
\centering
\includegraphics[width=\columnwidth]{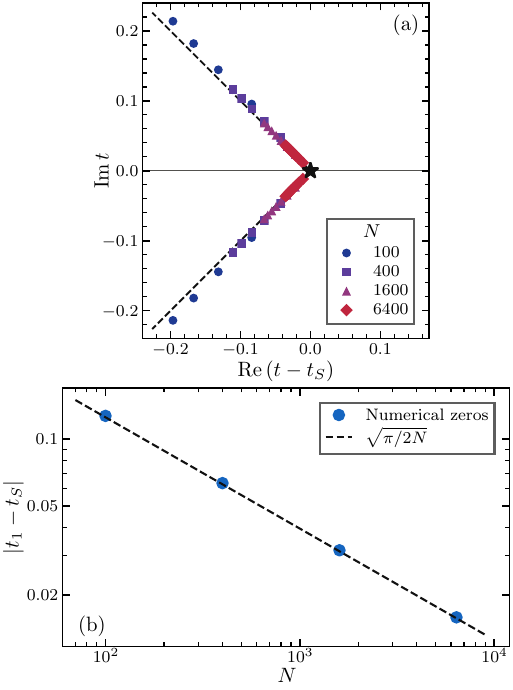}
\caption{Numerically found zeros of the $N$-clone partition function $\mathcal{Z}_N$, Eq.~(\ref{eq:cw}). (a) The zeros nearest $\tS$ (star) in complex diffusion time, closing on $\tS$ along rays at $45^\circ$ to the real axis (dashed). (b) Distance of the leading zero from $\tS$ against $N$, compared with $\sqrt{\pi/2N}$ from Eq.~(\ref{eq:cw_zeros}).}
\label{fig:speciation_zeros}
\end{figure}

Numerically found zeros of the full sum in Eq.~(\ref{eq:cw}) are shown in Fig.~\ref{fig:speciation_zeros} for $N=100$, 400, 1600, and 6400. They were found by a grid search and Newton refinement in double precision.
The zeros close in on $\tS$ along the $45^\circ$ rays as $N$ grows [Fig.~\ref{fig:speciation_zeros}(a)], and the distance of the leading zero from $\tS$ follows $\sqrt{\pi/2N}$ from $N=100$ to 6400 [Fig.~\ref{fig:speciation_zeros}(b)]. The zeros approach the real axis with a density that vanishes at $\tS$, and along rays at $45^\circ$ rather than in a line crossing the axis; thus speciation of the cloned system is a second-order transition (Sec.~\ref{sec:zeros}). On the real axis, the first derivative of the free energy is continuous at $\tS$ and the second jumps, as the specific heat does at the Curie--Weiss critical point. The two ordered phases do not exist above $\tS$; they emerge from the paramagnetic one at $\tS$, in contrast to collapse (Sec.~\ref{sec:collapse}), where two phases that exist on both sides of $\tC$ exchange dominance. The critical point $K=1$ is the same for every $N$, while at finite $N$ the leading zero lies a distance of order $N^{-1/2}$ from $\tS$ in both its real and imaginary parts, as in the finite-size scaling of the Curie--Weiss model. The point at which the zeros pinch the real axis, $K=1$, is the speciation time $\tS=\frac{1}{2}\ln(d\muT^2)$ found by Biroli et al.~\cite{biroli2024dynamical}, which the zero locus therefore locates independently of their analysis.

\section{Complex-time zero locus of collapse}
\label{sec:collapse}

\begin{figure*}
\centering
\includegraphics[width=\textwidth]{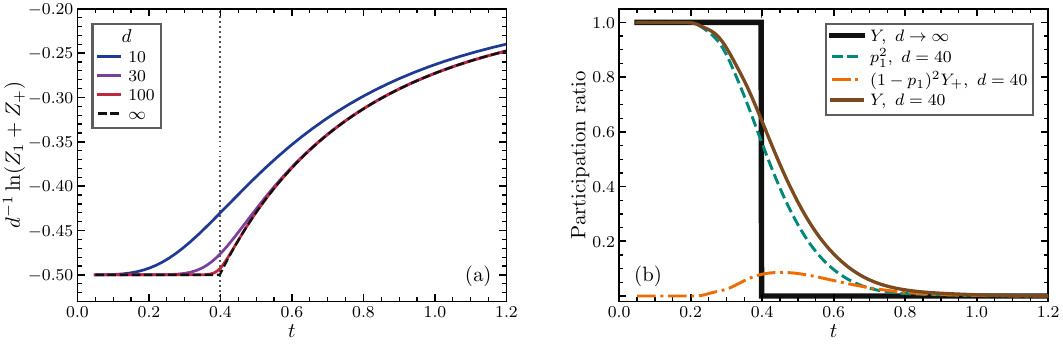}
\caption{Collapse on the real axis for $\alpha=0.3$ and $\sigma=1$. (a) Free-energy density $d^{-1}\ln(\Zone+\Zplus)$ at leading order in $d$, with $\tC$ marked by the vertical line. (b) Participation ratio $Y$, the order parameter of collapse, and its two parts, Eq.~(\ref{eq:Y_parts}), computed from the exact empirical weights at the typical point for $d=40$ ($n=e^{12}$), averaged over 400 training sets and vectors $\bz$, with the $d\to\infty$ step of $Y$.}
\label{fig:collapse_real}
\end{figure*}

As recognized by Biroli and coworkers, the noised empirical density of a trajectory splits near its own training point, as in Eq.~(\ref{eq:collapse_split}), into the contributions $\Zone$, $\Zplus$, and $\Zminus$ of Sec.~\ref{sec:diffusion:regimes}. With $n=e^{\alpha d}$, the logarithms of all three are proportional to $d$, so the number of training points $n$ and the dimension $d$ (number of pixels), which grow together at fixed $\alpha$, play the role of system size. The analysis below is carried out to leading exponential order in $d$. Keeping only the leading exponential order is justified by large deviations theory, and specifically by Laplace's principle: for $Z=e^{da}+e^{db}$ with $a>b$, $d^{-1}\ln Z = a + d^{-1}\ln(1+e^{-d(a-b)}) \to a$ as $d\to\infty$. The smaller term changes $\ln Z$ only by an exponentially small amount, and a prefactor of order one only adds a term of order $1/d$~\cite{touchette2009large,flindt2013trajectory}. Since $\Zminus/\Zplus\to0$ exponentially in $d$ (Sec.~\ref{sec:diffusion:regimes}), $\Zminus$ drops out in this way, and the partition function whose zeros locate collapse is
\begin{equation}
\Zone + \Zplus \simeq e^{-d/2}\left[1 + e^{d\left(\psip(t)+\frac{1}{2}\right)}\right],
\label{eq:ZC}
\end{equation}
with $\psip(t)$ the free-energy density of Eq.~(\ref{eq:psi_plus}). Therefore, collapse is a competition between the energy of a single close state, the trajectory's own training point, and the entropy of exponentially many farther ones, the time-parameterized REM $\Zplus$. Following Biroli et al., the density is evaluated at the typical point $\bx=\ba^1e^{-t}+\bz\sqrt{\Dt}$ of a trajectory that ends on $\ba^1$, with $\bz$ held fixed as $t$ varies, so that $\Zone=e^{-|\bz|^2/2}$ does not depend on $t$. The zeros located below are those of $\Zone+\Zplus$ at this point, as a function of $t$. The sum $\Zone+\Zplus$ is a REM with one isolated level, parameterized by time as in Biroli et al.

The order parameter of collapse is the ``participation ratio'':
\begin{equation}
Y = \sum_{\mu=1}^{n} p(\mu|\bx,t)^2,
\label{eq:Y}
\end{equation}
where $p(\mu|\bx,t)$ is the Boltzmann weight of Eq.~(\ref{eq:boltzmann_weight}). It is the probability that two backward trajectories leaving $\bx$ end on the same training point. In the traditional REM, the same quantity is the order parameter of the glass transition. It averages to zero in the high-temperature phase, where the weight is spread over exponentially many levels, and grows continuously below the freezing temperature~\cite{gross1984simplest,derrida1985sample}. Near the trajectory's own training point,
\begin{equation}
Y = p_1^2Y_1 + (1-p_1)^2 Y_+,
\label{eq:Y_parts}
\end{equation}
where $p_1 = \Zone/(\Zone+\Zplus)$ is the Boltzmann weight of that point, $Y_1=1$ is the participation ratio of the single level $\Zone$, and $Y_+$ is the participation ratio within $\Zplus$. Above $\tC$ the weight is spread over the rest of the class, and $Y\approx0$, so the trajectory generalizes. Below $\tC$ it sits on the trajectory's own training point, and $Y\approx1$, so the trajectory memorizes [Fig.~\ref{fig:collapse_real}(b)]. Whether $Y$ jumps at $\tC$ or grows continuously, as in the traditional REM, is what the zeros determine below.

The zeros of the traditional REM have been studied in complex temperature and in complex field~\cite{derrida1991zeroes,moukarzel1991numerical,moukarzel1992rem,moukarzel1992analytic,kabluchko2014complex}. At the freezing transition of the traditional REM, they meet the real axis along a line at $45^\circ$, with a density that vanishes there, as expected for a second-order transition~\cite{derrida1991zeroes}. The zeros of a single deterministic level competing with REM levels, the ferromagnetic REM, have been obtained in complex inverse temperature with the replica method, and for a first-order transition they form a line that meets the real axis at right angles~\cite{takahashi2011replica}. The diffusion time, however, does not enter as a temperature. Changing $t$ moves the mean and spread of the REM energy levels, their effective inverse temperature $1/\Dt$, and the weight of $\Zone$ relative to $\Zplus$ all at once, so complex $t$ is a different path through the parameters of the REM than complex temperature, and the zero locus along it is obtained below.

\subsection{The zero locus}
\label{sec:collapse:locus}

\begin{figure*}
\centering
\includegraphics[width=\textwidth]{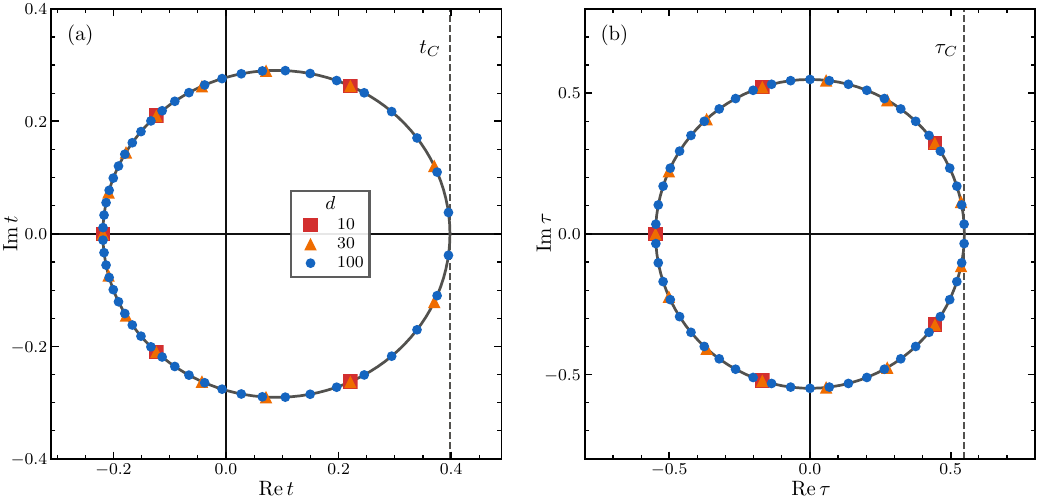}
\caption{Zeros of the collapse partition function $\Zone+\Zplus$, Eq.~(\ref{eq:collapse_zeros}), for $\alpha=0.3$ and $\sigma=1$. (a) Zeros in complex diffusion time, on the closed curve $\mathrm{Re}\,\psip(t)=-\frac{1}{2}$ (line), which crosses the real axis at $\tC$ (dashed line). (b) The same zeros in $\tau=\Dt/(\Dt+\sigma_t^2)$, on the circle $|\tau|=e^{-2\alpha}$, which crosses the real axis at $\tau_C$ (dashed line).}
\label{fig:collapse_zeros}
\end{figure*}

Applying the two-phase zero condition, Eq.~(\ref{eq:zero_condition}), with $Z_a=\Zone$ and $Z_b=\Zplus$ gives
\begin{equation}
d\left[\psip(t_k)+\frac{1}{2}\right] = \pm i\pi(2k-1), \qquad k=1,2,3,\ldots.
\label{eq:collapse_zeros}
\end{equation}
Because $\psip$ is real for real $t>0$, every zero lies off the positive real axis at finite $d$, and all of them lie on the curve $\mathrm{Re}\,\psip(t)=-\frac{1}{2}$, along which they are spaced in proportion to $1/d$. This curve crosses the real axis where $\psip(t)=-\frac{1}{2}$, the condition of Eq.~(\ref{eq:tC}), so the zero locus pinches the real axis as $d\to\infty$ at the collapse time $\tC$ found by Biroli et al. through independent methods.

The locus has a closed form. Writing $\psip+\frac{1}{2} = \alpha + \frac{1}{2}\ln\tau$ with $\tau = \Dt/(\Dt+\sigma_t^2)$, Eq.~(\ref{eq:collapse_zeros}) becomes
\begin{equation}
\tau_k = n^{-2/d}\,e^{2i\theta_k}, \qquad \theta_k = \pm\frac{\pi(2k-1)}{d},
\label{eq:tau_circle}
\end{equation}
so that in the variable $\tau$ the $d/2$ distinct zeros lie on a circle of radius $\tau_C = n^{-2/d} = e^{-2\alpha}$, uniformly spaced in angle. In diffusion time they follow from $e^{-2t_k} = (1-\tau_k)/(1-\gamma\tau_k)$ with $\gamma = 1-\sigma^2$, and the point $\tau=\tau_C$ on the real axis is Eq.~(\ref{eq:tC}). In this variable Eq.~(\ref{eq:ZC}) reads $e^{-d/2}[1+(\tau/\tau_C)^{d/2}]$, which has the same form as the ratio of the two phase contributions near a first-order transition in the fugacity, $(z/z_c)^{\Delta N}$, studied in our previous work~\cite{paul2026yanglee}. K.C.\ Lee's generalized circle theorem predicts that the zeros of such a transition lie on a circle to leading order~\cite{lee1994generalization}; for Eq.~(\ref{eq:ZC}) the circle is exact, $|\tau_k|=\tau_C$ for every $k$. The circle is the zero locus of the leading-order expression in Eq.~(\ref{eq:ZC}), and the zeros of the empirical sum $\Zone+\Zplus$ at finite $d$ depart from it away from $\tC$, where $\Zplus$ is no longer in its high-temperature phase and the annealed $\psip$ of Eq.~(\ref{eq:psi_plus}) does not apply. The zeros for $\alpha=0.3$ and $\sigma=1$ are shown in Fig.~\ref{fig:collapse_zeros} for $d=10$, 30, and 100, in complex diffusion time [Fig.~\ref{fig:collapse_zeros}(a)] and in $\tau$ [Fig.~\ref{fig:collapse_zeros}(b)].

\setcounter{dbltopnumber}{2}
\begin{table*}[t]
\caption{The two transitions of the backward process as seen through their zeros.}
\label{tab:comparison}
\newcommand{\tcell}[1]{\parbox[t]{0.35\textwidth}{\raggedright\strut #1\strut}}
\begin{ruledtabular}
\begin{tabular}{lll}
 & \tcell{Speciation, cloned system (Sec.~\ref{sec:speciation})} & \tcell{Collapse (Sec.~\ref{sec:collapse})} \\
\hline
Order & \tcell{second} & \tcell{first} \\
Complexified variable & \tcell{$t$, through the coupling $K=e^{2(\tS-t)}$} & \tcell{$t$, through $\tau=\Dt/(\Dt+\sigma_t^2)$} \\
Size parameter & \tcell{number of clones $N$ (constructed)} & \tcell{number of training points $n=e^{\alpha d}$ and dimension $d$} \\
States summed over & \tcell{class states $s_i$ of the clones ($2^N$)} & \tcell{training points ($n$)} \\
Order parameter & \tcell{distance of the meeting point from the midpoint, $\langle|x|\rangle_N$} & \tcell{participation ratio $Y$} \\
Phases at the transition & \tcell{two ordered phases emerge from one disordered phase} & \tcell{two phases exchange dominance} \\
Zeros near the transition & \tcell{rays at $45^\circ$} & \tcell{circle in $\tau$, crossing the real axis at right angles} \\
Leading zero & \tcell{$|t_1-\tS|\approx\sqrt{\pi/2N}$} & \tcell{$\mathrm{Im}\,t_1\approx\pi/(d\cdot\partial_t\psip(\tC))$} \\
\end{tabular}
\end{ruledtabular}
\end{table*}

\subsection{A first-order transition}
\label{sec:collapse:order}

The circle of zeros in $\tau$ [Fig.~\ref{fig:collapse_zeros}(b)] is the hallmark of a first-order transition (Sec.~\ref{sec:zeros}), in contrast to the $45^\circ$ approach of the zeros at the freezing transition of the traditional REM. Like any circle centered on the origin, it crosses the real axis at right angles, and so does the closed curve in diffusion time [Fig.~\ref{fig:collapse_zeros}(a)]. Near $\tC$, $\psip(t)\approx-\frac{1}{2}+\partial_t\psip(\tC)\cdot(t-\tC)$, and Eq.~(\ref{eq:collapse_zeros}) gives
\begin{equation}
t_k \approx \tC \pm \frac{i\pi(2k-1)}{d\cdot\partial_t\psip(\tC)},
\label{eq:collapse_line}
\end{equation}
a line of zeros perpendicular to the real axis with uniform spacing $2\pi/(d\cdot\partial_t\psip(\tC))$ and a density that stays finite at $\tC$, the local form of a first-order transition in Sec.~\ref{sec:zeros}~\cite{grossmann1967temperature,lee1994generalization}. Here the jump in the first derivative is $\Delta_1=\partial_t\psip(\tC)$, between the flat branch of $\Zone$ and the rising branch of $\Zplus$. The leading zero lies at $\mathrm{Im}\,t_1 \approx \pi/(d\cdot\partial_t\psip(\tC))$, which for $\alpha=0.3$ and $\sigma=1$, where $\tC=0.398$, is $3.82/d$.

On the real axis the same competition produces the behavior shown in Fig.~\ref{fig:collapse_real}. The free-energy density $d^{-1}\ln(\Zone+\Zplus)$ for $d=10$, 30, and 100 tends to $\max(-\frac{1}{2},\psip)$ as $d\to\infty$, which has a kink at $\tC$ [Fig.~\ref{fig:collapse_real}(a)]. The weight of the trajectory's own training point, $p_1 = [1+e^{d(\psip+1/2)}]^{-1}$, becomes a step from one to zero as $d\to\infty$, and with it the participation ratio $Y\approx p_1^2$ jumps from one to zero: collapse is a first-order transition of the order parameter, unlike the continuous growth of $Y$ at the freezing of the traditional REM. Figure~\ref{fig:collapse_real}(b) shows $Y$ and its two parts computed from the exact empirical weights at the typical point, for $d=40$ and $n=e^{12}\approx1.6\times10^5$, averaged over 400 independently drawn training sets and vectors $\bz$. The average over trajectories is expected to be broader than that for a single trajectory due to fluctuation effects. The term $p_1^2$ of the trajectory's own training point carries most of $Y$, and the participation within the rest of the class, $(1-p_1)^2Y_+$, adds at most about $0.08$ near $\tC$; the other class contributes less than $10^{-3}$ at all times.

At finite $n$ and $d$, as in real diffusion models, these steps are rounded. As discussed in Sec.~\ref{sec:zeros}, the leading zero's imaginary component dictates the range of this window and thus the size of the generalization and memorization regimes. Near $\tC$ the weight of the trajectory's own training point is $p_1=[1+e^{d\,\partial_t\psip(\tC)(t-\tC)}]^{-1}$, which is $1-p_b$ of Eq.~(\ref{eq:zeros_width}) with $\delta=t-\tC$ and $\mathrm{Im}\,\delta_1=\mathrm{Im}\,t_1$. The onset of memorization of a single trajectory therefore occupies a window of width of order $\mathrm{Im}\,t_1\approx3.82/d$ about $\tC$ for $\alpha=0.3$ and $\sigma=1$, which narrows as $1/d=\alpha/\ln n$ when $n$ and $d$ grow together at fixed $\alpha$.

\section{Discussion}
\label{sec:discussion}

The zero loci of the two transitions are compared in Table~\ref{tab:comparison}. Biroli et al.\ located both transition times~\cite{biroli2024dynamical}, and the zeros recover them as the points at which each locus pinches the real axis. What the zeros add is the width of each transition at finite size and the order of each transition, neither of which the transition times alone reveal. Speciation of the cloned system is a second-order transition, since its zeros approach $\tS$ along Abe's $45^\circ$ rays with a density that vanishes at the real axis, and its two ordered phases emerge continuously from the paramagnetic one, consistent with Ambrogioni's argument from the mean-field limit of a ``generative bath''~\cite{ambrogioni2025statistical}. Collapse is a first-order transition, since in the variable $\tau$ its zeros lie on a circle, which crosses the real axis at right angles with a finite density of zeros, and its order parameter steps from one to zero. For speciation, the classification rests on the exact reduction of the cloned system to the Curie--Weiss magnet, whose zero locus Abe found~\cite{abe1967zeros}. For collapse, it rests on the zero locus of a single level competing with the time-parameterized REM identified by Biroli et al. This locus lies on the circle predicted by K.C.\ Lee's theorem~\cite{lee1994generalization}.

The first-order character of collapse does not follow from the mapping onto the REM alone. The freezing transition of the traditional REM is continuous: its participation ratio grows continuously below the freezing temperature~\cite{gross1984simplest,derrida1985sample}, and its zeros meet the real axis at $45^\circ$~\cite{derrida1991zeroes}. Collapse is instead decided by the competition between the trajectory's own training point, a single level $\Zone$, and the REM $\Zplus$ formed by the rest of its class, and a two-term competition of this kind gives a first-order transition, as for the ferromagnetic REM~\cite{takahashi2011replica}.

Viewed through K.C.\ Lee's two-phase picture, the two transitions also differ in how their phases arise. At the first-order transition of collapse, $\Zone$ and $\Zplus$ are both present on the real axis on either side of $\tC$, and the transition is the point at which their free-energy densities cross, so that the two exchange dominance. At the second-order transition of speciation there is no such crossing: instead, for $t>\tS$ the ferromagnetic (speciated) saddles sit on the imaginary axis in complex $x$, off the real $x$ axis over which the integral for $\mathcal{Z}_N$ is taken, so they do not contribute at real $t$. As $t$ decreases toward $\tS$, they move along the imaginary axis toward the origin, where they merge with the paramagnetic (unspeciated) saddle at $\tS$. For $t<\tS$ they move apart along the real axis, where they are the peaks of $p_N(x)$, toward their final values of the order parameter on either side of the origin; this real-axis part of the motion in $x$ is seen in Fig.~\ref{fig:clones}. In this sense, a first-order transition is a competition between two phases, and a second-order transition is the birth of one.

The size parameters of the two transitions differ in kind. For collapse they are the number of training points $n$ and the dimension $d$, which grow together as $n=e^{\alpha d}$. With the exact empirical score, both are properties of the model and its training set, so the width of order $1/d=\alpha/\ln n$ set by the leading zero applies directly to the onset of memorization of a single sample for a finite training set at finite $d$. Biroli et al.\ identified a curse of dimensionality in Eq.~(\ref{eq:tC}): with the exact empirical score, avoiding collapse requires an exponential number of training points if $d$ is to be increased, which in practice is circumvented by learned scores that are smoother than the exact one~\cite{biroli2024dynamical}. A single trajectory speciates over a window of order one in $t$, as found by Biroli et al., and its zeros do not approach the real axis (Sec.~\ref{sec:speciation}). The sharp transition studied here arises only in the ensemble of cloned trajectories. Ambrogioni also identified a Curie--Weiss structure in diffusion models, for the similar model of a two-point Dirac-delta dataset, with symmetry breaking in the generative dynamics, and postulated a ``generative bath'' whose many-site limit is a Curie--Weiss model~\cite{ambrogioni2025statistical}. Here the $N$-clone object is not postulated: it is the joint density of $N$ independent cloned trajectories of the diffusion model itself, its coupling $K=e^{2(\tS-t)}$ follows from the Gaussian mixture of Biroli et al., its critical point is their speciation time, and its zeros classify the transition.

\section{Conclusion}
\label{sec:conclusion}

In this work, the Yang--Lee zeros of the two dynamical transitions of the diffusion model of Biroli et al.\ were located in complex diffusion time, the first partition-function zeros located for a statistical-mechanics model of machine learning. For speciation, $N$ cloned backward trajectories required to meet at a common point were introduced, and their joint density was shown to be identical to the partition function of the Curie--Weiss magnet, with a coupling $K=e^{2(\tS-t)}$ set by the diffusion time. The zeros of this joint density therefore approach the speciation time $\tS$ along Abe's $45^\circ$ rays, and speciation of the cloned system is a second-order transition. Setting the jump in the first derivative of the free energy to zero extended K.C.\ Lee's two-phase cumulant expansion, developed for first-order transitions, to this second-order transition, and the known zeros of the joint density follow its leading term with a jump of $3/2$ in the second derivative. For collapse, the competition identified by Biroli et al.\ between a trajectory's own training point and the time-parameterized REM formed by the rest of its class gives zeros that lie on a circle in the variable $\tau=\Dt/(\Dt+\sigma_t^2)$ and pinch the real axis at the collapse time $\tC$. Collapse is therefore a first-order transition, unlike the continuous freezing transition of the traditional REM.

To the transition times found by Biroli et al., the zeros thus add the order of each transition and its width at finite size, which is set by the leading zero: of order $N^{-1/2}$ for speciation of the cloned system, and of order $1/d=\alpha/\ln n$ for collapse, in the number of training points $n$ and the dimension $d$. The two transitions are the edges of regime II, the part of the backward process in which the model generalizes. Speciation opens this window and collapse, the onset of memorization, closes it. So, the zero loci classify both edges of the window of generalization. Furthermore, the leading zero of collapse sets the width of the memorization regime for a finite training set.

The analysis carries the two-phase decomposition and K.C.\ Lee's circle theorem, used for the Lennard-Jones fluid in our previous work~\cite{paul2026yanglee}, over to a model of learning rather than of physical matter. What the higher terms of the expansion give at $\Delta_1=0$, and what loci form when the first nonzero jump is in a higher derivative, are open questions. The results here concern the exact empirical score, with which every trajectory eventually memorizes. Trained diffusion models generalize because their score is learned only approximately~\cite{kadkhodaie2024generalization,yoon2023diffusion,biroli2024dynamical}, and the regimes of training itself, such as overfitting and the delayed generalization known as grokking~\cite{power2022grokking}, are natural places to look next for partition-function zeros. The zero loci associated with these phenomena may have practical implications for the use and training of real machine learning models. We hope that, through the example of this model system, the statistical mechanics of learning community will see the utility of Yang--Lee analysis for understanding learning models, and view this route as a viable alternative to the traditional methods of solving directly for the entropy and free energy.

\begin{acknowledgments}
This work was supported by an NSF Graduate Research Fellowship under Grant No. DGE-2039655. We thank Prof.\ Will Gutekunst for stimulating discussions and unwavering support of this work. We thank Chris DuPre for insightful discussions.
\end{acknowledgments}

\bibliographystyle{apsrev4-2}
\bibliography{refs}

\end{document}